# Two-Dimensional Nonequilibrium Spin Dynamics at Strong Spin-Orbit $Bi/Bi_2O_3$ Interfaces

Roberteau D. Harris, Meghan A. Seibel, and Rakhim R. Rakhimov*

*Department of Chemistry and Center for Materials Research, Norfolk State University, Norfolk, Virginia 23504, USA*

**Author to whom correspondence should be addressed: rrakhim@nsu.edu*

***Abstract***—Under forward and backward magnetic-field scans, thermally oxidized bismuth ($Bi/Bi_2O_3$) hopper crystals exhibit both a broad ferromagnetic resonance (FMR) extending up to 7000 G and a sharp low-field microwave absorption (LFMA) drop near zero field at room temperature. Although measured on macroscopic stepped crystals, the continuous-wave X-band spectra are independent of sample orientation ($0° \leq \theta \leq 180°$), confirming that the active spin dynamics are confined to an isotropic, three-dimensionally distributed network of quasi-two-dimensional (2D) $Bi/Bi_2O_3$ interfaces. Comparing forward and backward scans ($0 \rightarrow 7000$ G $\rightarrow 0$) cleanly separates two coexisting dissipation regimes: (i) a nonhysteretic broad FMR wing that overlaps identically on both scan directions and rises into an inflection plateau near 7000 G—characterized by a spin-orbit-broadened linewidth $\Delta B_{\mathrm{SOC}} \gtrsim 1.1 \times 10^4$ G and an effective Gilbert damping parameter $\alpha_{\mathrm{SOC}} > 1$, placing the interfacial spin precession deep in the overdamped spin-orbit regime—and (ii) a scan-direction-asymmetric LFMA drop emerging exclusively during the forward scan ($0 \rightarrow 7000$ G) at a characteristic minimum field $B_{\mathrm{min}} \approx 10–15$ G that is completely absent on the backward scan (7000 G $\rightarrow 0$). Varying the linear magnetic-field sweep rate $V = dB/dt$ reveals a power-law scaling $B_{\mathrm{min}} = 0.581\ V^{0.734}$ with a critical exponent $\beta = 0.73 \pm 0.02$ ($R^2 = 0.9918$ across $N = 15$ sweep rates), in quantitative agreement with the theoretical 2D overdamped nonequilibrium critical exponent $\beta = 3/4$, and yields a macroscopic collective depinning relaxation timescale $\tau_{\mathrm{rel}} \approx 0.18–0.21$ s. These results demonstrate how interfacial Rashba spin-orbit coupling and oxygen-vacancy defect spins govern both high-field overdamped FMR and universal 2D low-field nonequilibrium relaxation.

## I. INTRODUCTION

Heavy-element metal–oxide interfaces provide an exceptional platform for exploring spin-orbit-coupled magnetism and nonequilibrium spin relaxation at ambient temperatures [1,2]. Among heavy main-group elements, bismuth (Bi, $Z = 83$) exhibits the largest atomic spin-orbit coupling among stable nonradioactive elements, which drives giant Rashba spin splitting at broken-inversion-symmetry surfaces and interfaces [3,4]. When metallic bismuth undergoes controlled surface oxidation, a thin native bismuth oxide ($Bi_2O_3$) overlayer forms directly on the metallic core. Recent magnetometry and spectroscopic investigations by Morozov *et al.* [5] revealed that $Bi/Bi_2O_3$ core–shell nanocomposites sustain robust room-temperature ferromagnetism mediated by oxygen vacancies and interfacial charge transfer, despite both bulk Bi (diamagnetic semimetal) and stoichiometric $Bi_2O_3$ (diamagnetic insulator) being nonmagnetic in isolation.

A central open question for such heavy-element interfacial magnets is how strong spin-orbit coupling shapes spin dissipation across vastly different magnetic-field and time scales. In conventional ferromagnetic resonance (FMR), weak spin-orbit coupling produces a narrow Lorentzian derivative line near the Larmor resonance field $B_{\mathrm{res}} = h\nu/(g\mu_{\mathrm{B}})$, with a Gilbert damping parameter $\alpha \ll 1$ [6,7]. At strong spin-orbit interfaces such as $Bi/Bi_2O_3$, however, interfacial Rashba fields and spin-momentum locking strongly enhance spin-flip scattering, broadening the FMR linewidth into the heavily overdamped regime ($\alpha_{\mathrm{SOC}} > 1$) where the absorption peak shifts far above standard X-band field ranges and appears as a broad, monotonic wing up to 7000 G. Simultaneously, near zero applied magnetic field, pinned interfacial defect spins coupled to the Rashba spin texture can exhibit nonresonant low-field microwave absorption (LFMA)—a sensitive continuous-wave probe of low-field spin dynamics, magnetic hysteresis, and sweep-rate-dependent relaxation [8–10].

Separating static high-field overdamped FMR from dynamic low-field nonequilibrium relaxation within a single continuous-wave experiment requires both dimensional control and controlled magnetic-field sweep kinetics. Thermally oxidized bismuth hopper crystals offer a uniquely advantageous geometry for this purpose. Hopper crystals grow via preferential edge nucleation, producing nested, stepped terraces oriented across all three spatial axes [11]. Surface oxidation converts these stepped facets into a three-dimensionally distributed, quasi-two-dimensional (2D) $Bi/Bi_2O_3$ interfacial network. Here, we exploit forward and backward magnetic-field scans ($0 \rightarrow 7000$ G $\rightarrow 0$), sample-rotation invariance, and variable linear sweep rates ($V = dB/dt$) to disentangle coexisting high-field overdamped FMR and low-field nonequilibrium LFMA in thermally oxidized $Bi/Bi_2O_3$ hopper crystals at room temperature (295 K). We show that while the broad high-field FMR wing is completely nonhysteretic and scan-direction-independent, the sharp low-field LFMA drop at $B_{\text{min}} \approx 10–15$ G appears exclusively on the forward scan and obeys the universal 2D overdamped nonequilibrium power law $B_{\text{min}} \propto V_{\beta}$ with $\beta = 0.73 \pm 0.02$ ($\beta = 3/4$), revealing a macroscopic collective depinning timescale $\tau_{\text{rel}} \approx 0.18–0.21$ s.

## II. EXPERIMENTAL DETAILS

Bismuth hopper crystals were synthesized from high-purity metallic bismuth (Sigma-Aldrich, 99.99% purity) following the controlled melt-crystallization and seed-pulling procedure of Milan *et al.* [11], yielding macroscopic millimeter-scale crystals (~2–4 mm) with characteristic nested, stepped skeletal terraces. Upon extraction of the hot crystal from the melt (~271 °C) into ambient air, natural surface oxidation formed a thin, conformal native $Bi_2O_3$ overlayer over the underlying metallic Bi lattice while preserving the macroscopic hopper morphology. Because the stepped facets span orthogonal crystallographic orientations across the hopper cavities, the resulting $Bi/Bi_2O_3$ boundary forms an isotropic, three-dimensionally folded ensemble of quasi-2D metal–oxide interfaces.

Continuous-wave X-band microwave absorption measurements were performed at room temperature (295 K) using a Bruker EMX-Plus electron paramagnetic resonance (EPR) spectrometer operating at a microwave frequency of $\nu \approx 9.8$ GHz. Individual thermally oxidized $Bi/Bi_2O_3$ hopper crystals were mounted on a low-background quartz rod attached to a programmable goniometer. Standard phase-sensitive detection with 100 kHz magnetic-field modulation was employed, recording the first-derivative microwave absorption signal $dP/dB$ as a function of the externally applied static magnetic field $B$. Spectra were recorded at a non-saturating microwave power of 2 mW and a modulation amplitude of 1 G.

Three complementary spectroscopic protocols were carried out: (i) Orientation-dependence measurements, in which the crystal was rotated through polar angles $0° \leq \theta \leq 180°$ relative to the applied magnetic field $B$ at fixed sweep rate to test whether the microwave response arises from bulk magnetocrystalline anisotropy or from an isotropic distribution of quasi-2D interfaces; (ii) Forward and backward magnetic-field scans ($0 \rightarrow 7000$ G $\rightarrow 0$), in which the magnetic field was swept linearly upward from 0 to 7000 G (forward scan) and immediately reversed from 7000 G back to 0 G (backward scan) at identical sweep rates to distinguish nonhysteretic FMR absorption from scan-direction-asymmetric nonequilibrium LFMA; and (iii) Sweep-rate kinetic measurements across $N = 15$ distinct linear magnetic-field sweep rates $V = dB/dt$ spanning 1–200 G/s, tracking the low-field LFMA minimum position $B_{\text{min}}(V)$ to extract the dynamic critical scaling exponent $\beta$ and characteristic interfacial relaxation timescale.

To confirm that this behavior represents true physical relaxation rather than an electronic artifact, all spectra were recorded using a fixed, ultra-fast lock-in time constant of $\tau = 0.01$ ms. Even at our maximum linear sweep rate of $V = 200$ G/s, this restricts the electronic tracking lag to $\Delta B_{\text{RC}} = V\tau \leq 0.002$ G—nearly four orders of magnitude smaller than the observed 10–15 G shift (consistent with the complete absence of scan-direction lag in the coexisting high-field FMR wing)—definitively decoupling the low-field dynamics from instrumental artifacts and confirming intrinsic nonequilibrium spin relaxation.

## III. RESULTS

Figure 1 presents a representative full-range continuous-wave X-band microwave absorption derivative spectrum ($dP/dB$) of a thermally oxidized $Bi/Bi_2O_3$ hopper crystal recorded during a forward magnetic-field scan (0 → 7000 G) at room temperature (295 K). The spectrum comprises two distinct features: a sharp low-field drop near zero magnetic field followed by a broad, smoothly rising high-field absorption wing that approaches an inflection plateau near 7000 G. Rotating the macroscopic crystal through polar angles $0° \leq \theta \leq 180°$ relative to the applied magnetic field $B$ produces no measurable shift in resonance field, no variation in spectral amplitude, and no change in line shape within experimental noise.

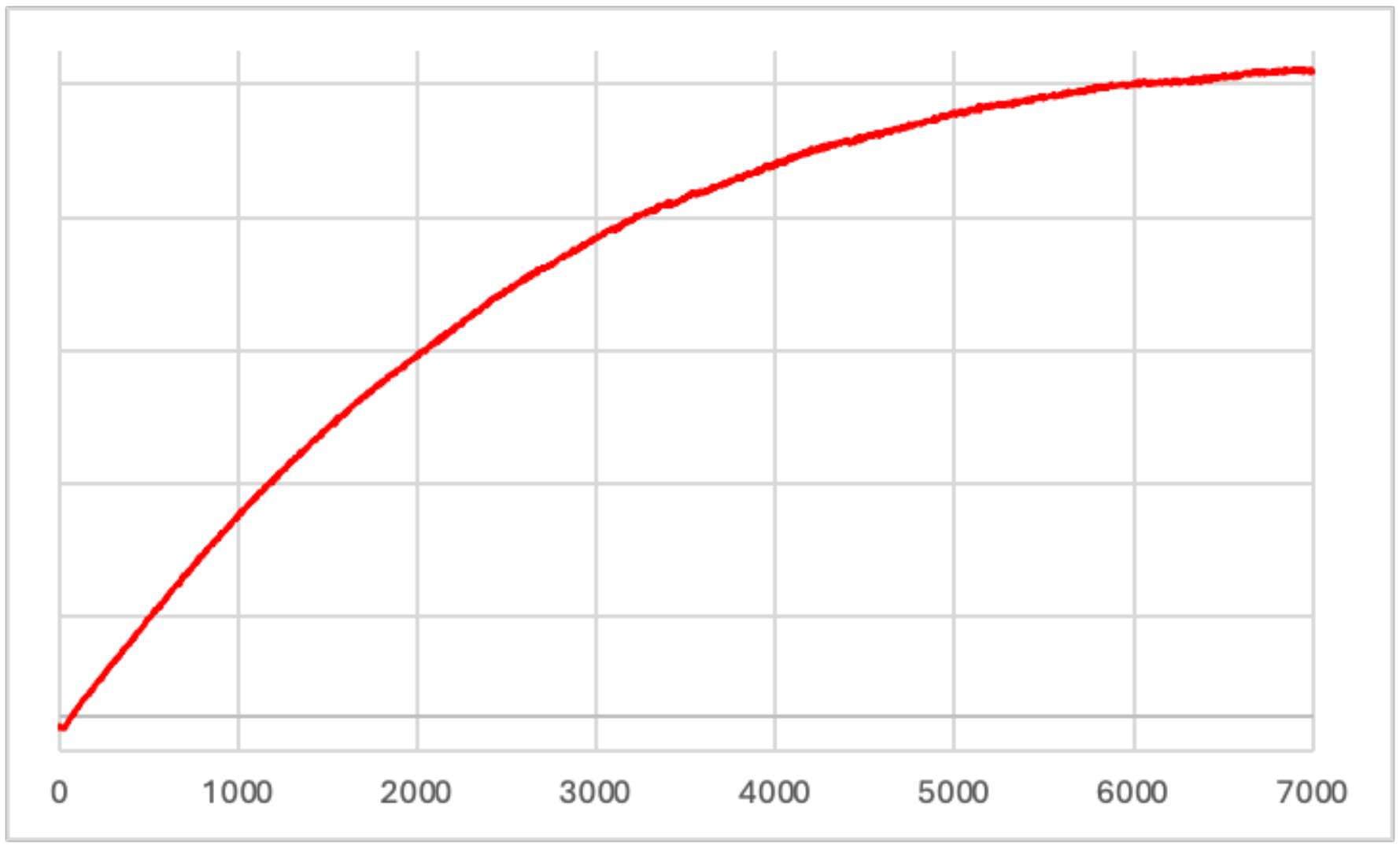

Magnetic field, G

**FIG. 1.** Room-temperature (295 K) continuous-wave X-band microwave absorption derivative spectrum ($dP/dB$) of a thermally oxidized $Bi/Bi_2O_3$ hopper crystal recorded during a forward magnetic-field scan (0 → 7000 G), showing the sharp low-field drop near zero field and the broad high-field FMR wing rising toward an inflection plateau near 7000 G.

In a bulk three-dimensional ferromagnet with macroscopic shape or magnetocrystalline anisotropy, rotating the specimen relative to $B$ produces pronounced angular shifts in resonance field and linewidth due to demagnetizing factors and preferred magnetization axes. The complete absence of angular dispersion across $0° \leq \theta \leq 180°$ rules out bulk three-dimensional shape or magnetocrystalline anisotropy and demonstrates that the microwave-active spins reside within thin, quasi-2D $Bi/Bi_2O_3$ interfacial layers coating the stepped hopper terraces. Because the nested hopper facets are distributed isotropically across all spatial orientations, any arbitrary orientation of $B$ samples an identical orientational average of 2D interfacial patches, rendering the macroscopic microwave response completely rotationally invariant.

In sharp contrast to the high-field wing, the low-field region (0–700 G) exhibits pronounced asymmetry between the forward and backward scan directions (Fig. 2). During the forward scan starting from zero field, $dP/dB$ plunges sharply into a narrow negative dip reaching a well-defined minimum at $B_{min} \approx 10–15$ G before recovering smoothly onto the rising FMR baseline above ~50–100 G. On the backward scan (700 G → 0), however, this sharp low-field dip is completely absent; instead, the signal descends smoothly along the FMR wing all the way down to $B = 0$ without any negative excursion. This scan-direction asymmetry demonstrates that the LFMA dip arises from a nonequilibrium depinning transition triggered specifically when the interfacial spin ensemble is driven away from its zero-field pinned state.

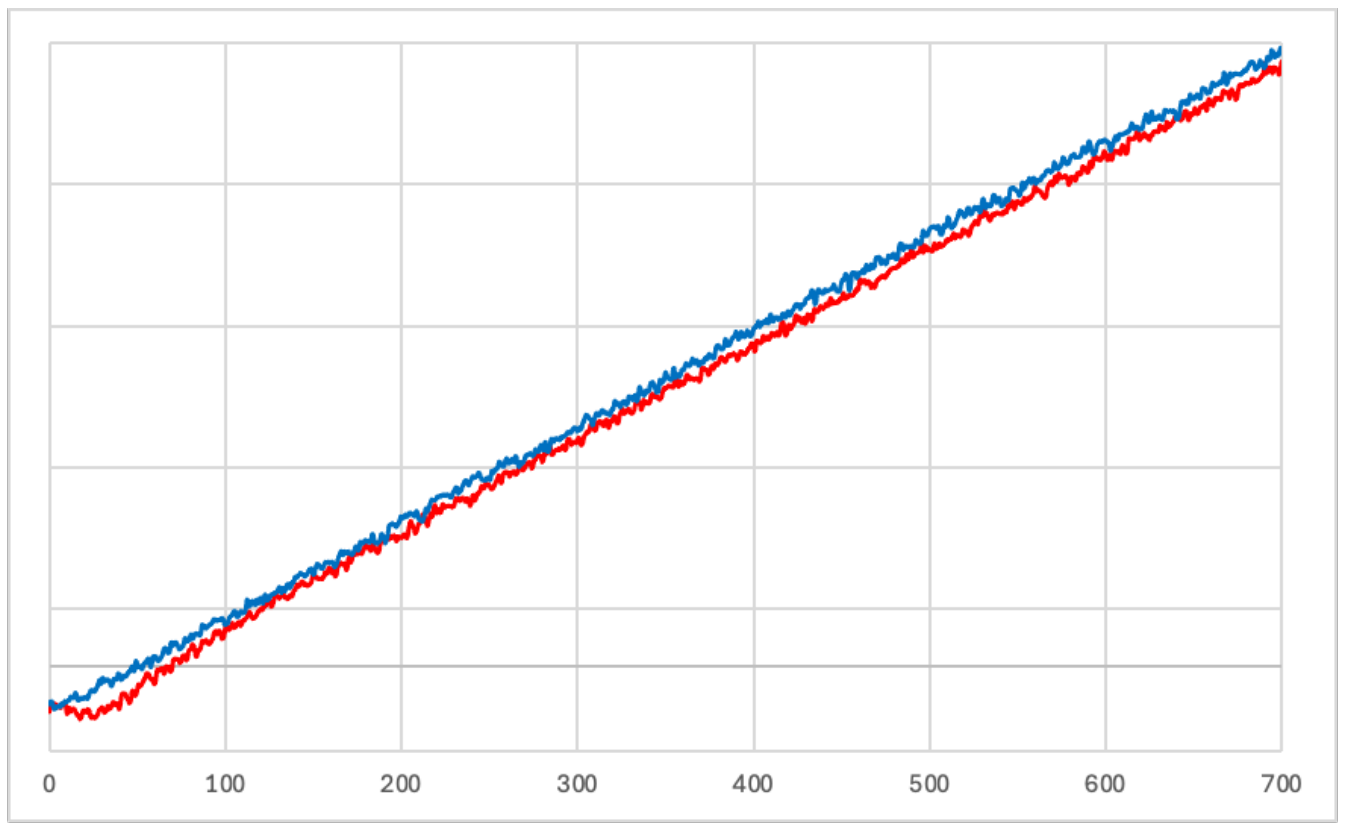

Magnetic field, G

**FIG. 2.** Expanded view of the low-field region (0–700 G), showing the sharp scan-direction-asymmetric LFMA drop at $B_{\text{min}} \approx 10–15$ G that appears exclusively during the forward scan (0 → 700 G) and is absent on the backward scan (700 G → 0).

Our field-velocity sweeps $V = dB/dt$ in the $Bi/Bi_2O_3$ system reveal a pronounced peak shift of the LFMA minimum position $B_{min}$ to higher magnetic fields as the scan speed increases (Fig. 3). This dynamic lag completely vanishes under slow, near-equilibrium scans $V = dB/dt = 1$ G/s.

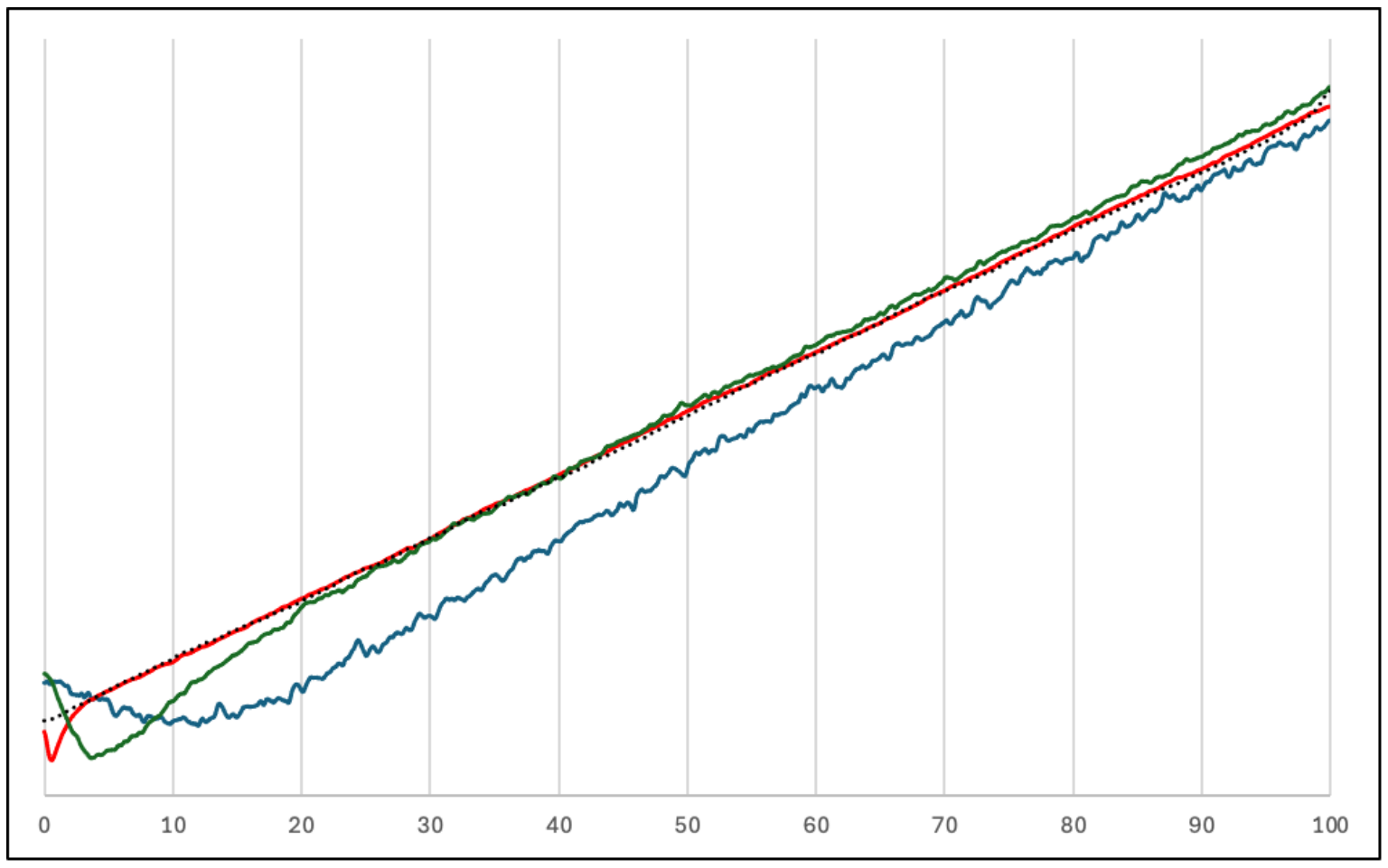

Magnetic field, G

**FIG. 3.** LFMA spectra (recorded as EPR signals) with variable magnetic field speed scan showing the minimum dip position $B_{min}$ shift to higher magnetic field with faster scan from 0 to 100 Gauss. The dotted line is recorded using the backward scan of the magnetic field from 100 Gauss to 0 and shows distinct standard hysteresis.

Plotting $\ln B_{\text{min}}$ against $\ln \text{V}$ across all $N = 15$ sweep rates reveals a strictly linear relationship over the entire experimental range (Fig. 4). Least-squares linear regression yields

$$\ln B_{\text{min}} = -0.5426 + 0.7342 \ln V, \tag{1}$$

with a coefficient of determination $R^2 = 0.9918$. Exponentiating Eq. (1) gives the exact empirical power-law scaling relation

$$B_{\text{min}}(V) = A\,V^{\beta} = 0.581\,V^{0.734}, \tag{2}$$

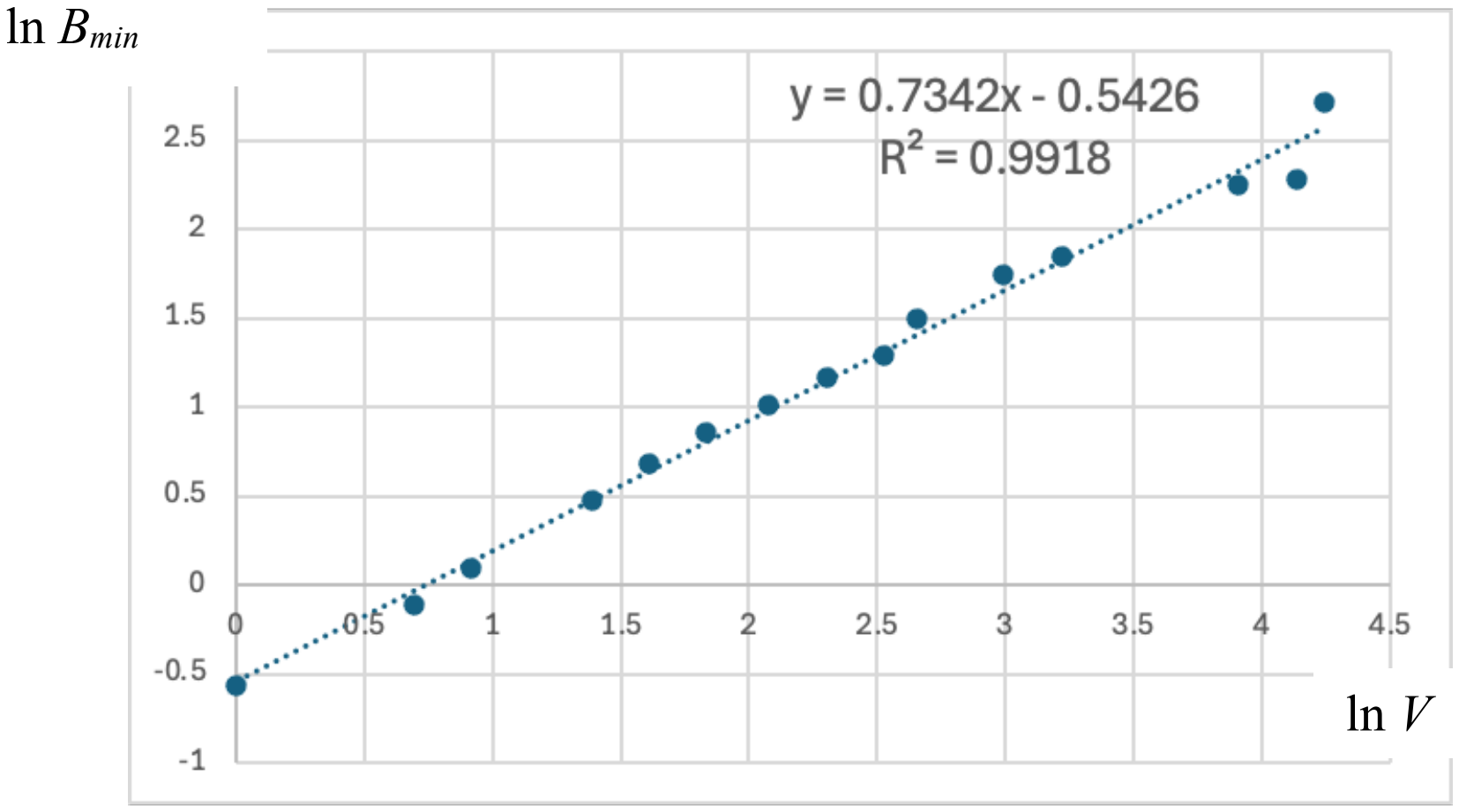

FIG. 4. Double-logarithmic plot of $\ln B_{\text{min}}$ versus $\ln V$ across $N = 15$ sweep rates. The solid line is the linear least-squares fit $\ln B_{\text{min}} = -0.5426 + 0.7342 \ln V$ ($B_{\text{min}} = 0.581\ V^{0.734}$, $R^2 = 0.9918$), yielding a dynamic critical exponent $\beta = 0.73 \pm 0.02$ in quantitative agreement with the theoretical 2D overdamped nonequilibrium exponent $\beta = 3/4$.

where $B_{\text{min}}$ is expressed in G and $V$ in G/s, the nonuniversal prefactor is $A = 0.581\ \text{G}^{0.266} \cdot \text{s}^{0.734}$, and the dynamic scaling exponent is $\beta = 0.73 \pm 0.02$. Within experimental uncertainty, $\beta = 0.73 \pm 0.02$ agrees quantitatively with the exact rational exponent $\beta = 3/4 = 0.75$ predicted for nonequilibrium critical depinning in two-dimensional overdamped spin systems [12–14]. Furthermore, evaluating the characteristic sweep timescale $\tau_{\text{rel}} = B_{\text{min}}/V$ at the observed dip positions ($B_{\text{min}} \approx 10–15$ G) yields a macroscopic collective depinning relaxation timescale $\tau_{\text{rel}} \approx 0.18–0.21$ s at room temperature.

# IV. DISCUSSION

## *A. Universal 2D Nonequilibrium Scaling and Interfacial Relaxation Time*

The power-law scaling $B_{\text{min}} = A\ V_\beta$ with $\beta = 0.73 \pm 0.02$ directly reflects dynamic critical slowing down as the 2D interfacial spin ensemble is swept out of its zero-field pinned configuration [12–14]. Near zero applied field, interfacial defect moments are locked into metastable domain patches by local Rashba spin-orbit anisotropy and random exchange fields. When the external magnetic field increases linearly at rate $V = dB/dt$, the instantaneous sweep timescale $t_{\text{sweep}}(B) = B/V$ competes against the field-dependent collective relaxation time $\tau_{\text{rel}}(B)$ of the 2D spin network. In the vicinity of a 2D overdamped depinning instability, critical slowing down causes the collective relaxation time to diverge toward zero field as $\tau_{\text{rel}}(B) = \tau_0\ (B/B_0){-}\text{z}\nu$, where $z$ and $\nu$ are the dynamic and correlation-length critical exponents and $B_0$ is the microscopic interfacial pinning field scale.

The nonresonant microwave absorption drop peaks at the crossover field $B_{\text{min}}$ where the external sweep rate matches the internal relaxation rate, $B_{\text{min}}/V \approx \tau_{\text{rel}}(B_{\text{min}})$, which yields

$$B_{\text{min}}(V) = (c_\beta\ \tau_0\ B_0^{(1-\beta)/\beta})_\beta\ V_\beta, \quad \beta = 1 / (1 + z\nu)\ . \tag{3}$$

In two spatial dimensions ($d = 2$) with nonconserved, overdamped spin dynamics (Model A / quenched Edwards–Wilkinson depinning universality class), $z\nu = 1/3$, giving the exact theoretical exponent $\beta = 1/(1 + 1/3) = 3/4 = 0.75$ [12–14]. Our experimental exponent $\beta = 0.73 \pm 0.02$ ($R^2 = 0.9918$) provides direct experimental confirmation of 2D overdamped nonequilibrium scaling at the $Bi/Bi_2O_3$ boundary. While the exponent $\beta$ is fixed universally by dimensionality and symmetry, the nonuniversal prefactor $A = 0.581\ \text{G}^{0.266} \cdot \text{s}^{0.734}$ encodes the material-specific zero-field relaxation scale $\tau_0$ and Rashba pinning barrier of the interface. The resulting collective depinning time $\tau_{\text{rel}} \approx 0.18$–$0.21$ s (~200 ms) is eight to ten orders of magnitude slower than single-spin paramagnetic relaxation ($T_1 \sim 10^{-9}$–$10^{-6}$ s), demonstrating that the forward-scan LFMA dip probes the cooperative reorganization of coupled 2D interfacial spin patches rather than isolated point defects. On the backward scan (7000 G $\rightarrow$ 0), the interfacial moments arrive at low field already aligned by the high-field sweep and relax adiabatically without crossing a zero-field depinning barrier, explaining the complete absence of the LFMA dip on the return sweep.

All measurements reported here were performed at room temperature (295 K), where $Bi/Bi_2O_3$ interfaces sustain stable room-temperature magnetic order [5] and practical spintronic functionality. Within the 2D nonequilibrium scaling framework, thermal fluctuations renormalize the nonuniversal relaxation prefactor $A(T)$ [via $\tau_0(T)$] while leaving the universal dynamic exponent $\beta = 0.73 \pm 0.02$ invariant across the pinned interfacial regime; mapping $A(T)$ across variable temperatures represents an attractive avenue for future work to extract the microscopic Rashba pinning energy barrier.

### *B. Microscopic Origin: Interfacial Oxygen Vacancies and Rashba Spin-Orbit Coupling*

Microscopically, the coexistence of room-temperature ferromagnetism, giant spin-orbit damping, and 2D nonequilibrium depinning arises from the interplay between oxygen-vacancy defect moments in the $Bi_2O_3$ overlayer and Rashba-split electronic states at the metallic Bi boundary [2,4,5]. During thermal oxidation of Bi hopper crystals, incomplete oxygen incorporation near the metal–oxide boundary generates a high density of oxygen vacancies ($V_{\text{O}}$). Each vacancy traps unpaired electrons in localized Bi $6p$–O $2p$ hybrid orbitals, creating local $S = 1/2$ magnetic moments.

In isolation, dilute $V_{\text{O}}$ centers would yield a narrow paramagnetic EPR line near $g \approx 2.00$ ($B \approx 3350$–$3500$ G at X-band). At the $Bi/Bi_2O_3$ interface, however, broken inversion symmetry normal to each hopper terrace generates a strong interfacial electric field $E_{\text{int}} = E_z\,\hat{\text{n}}$, which couples to the conduction electrons of metallic Bi via the Rashba Hamiltonian $H_{\text{R}} = \alpha_R\,(\boldsymbol{\sigma} \times \mathbf{k}) \cdot \hat{\text{n}}$ [2,4]. These spin-momentum-locked interfacial states mediate long-range RKKY-like and Dzyaloshinskii–Moriya exchange interactions among the $V_{\text{O}}$ defect moments, stabilizing two-dimensional ferromagnetic order at 295 K [5,15]. Simultaneously, strong spin-orbit scattering at the Rashba interface locks the local magnetic anisotropy axis to the 2D plane of each stepped hopper terrace, producing the zero-field pinning barrier responsible for the forward-scan LFMA depinning transition.

### *C. Landau–Lifshitz–Gilbert Analysis of the Overdamped FMR Plateau*

The broad, nonhysteretic high-field FMR wing rising into an inflection plateau near 7000 G (Fig. 1) provides a direct quantitative bound on the interfacial spin-orbit damping. Within the Landau–Lifshitz–Gilbert (LLG) formalism, the magnetization dynamics of a ferromagnetic layer under an effective field $B_{\text{eff}}$ are governed by [6,7]

$$d\mathbf{M}/dt = -\gamma\,(\mathbf{M} \times B_{\text{eff}}) + (\alpha_{\text{SOC}} / M_s)\,(\mathbf{M} \times d\mathbf{M}/dt)\,, \tag{4}$$

where $\gamma = g\mu_{\text{B}}/\hbar$ is the gyromagnetic ratio, $M_s$ is the saturation magnetization, and $\alpha_{\text{SOC}}$ is the effective Gilbert damping parameter enhanced by interfacial spin pumping and Rashba spin-orbit scattering [2,15]. For a Lorentzian microwave absorption profile $P(B) \propto \Delta B / [(B - B_{\text{res}})^2 + \Delta B^2]$, the continuous-wave first derivative $dP/dB$ reaches its positive inflection maximum at

$$B_{\text{infl}} = B_{\text{res}} - \Delta B_{\text{SOC}} / \sqrt{3}\,, \tag{5}$$

where $\Delta B_{\mathrm{SOC}}$ is the half-width at half-maximum spin-orbit-broadened linewidth. Because the experimental derivative spectrum rises monotonically across the entire accessible field window and approaches its inflection plateau near $B_{\mathrm{infl}} \gtrsim 7000$ G without crossing zero (which would mark $B_{\mathrm{res}}$), both the resonance center and the linewidth satisfy $B_{\mathrm{res}} > 10^4$ G and $\Delta B_{\mathrm{SOC}} = \sqrt{3}\,(B_{\mathrm{res}} - B_{\mathrm{infl}}) \gtrsim 1.1 \times 10^4$ G. Relating the spin-orbit linewidth to the effective Gilbert damping via the standard LLG relation

$$\alpha_{\mathrm{SOC}} = \gamma \, \Delta B_{\mathrm{SOC}} / (2\pi\nu) , \tag{6}$$

with $\nu \approx 9.8$ GHz ($2\pi\nu/\gamma \approx 3500$ G for $g \approx 2$), the lower bound $\Delta B_{\mathrm{SOC}} \gtrsim 1.1 \times 10^4$ G yields an effective Gilbert damping parameter $\alpha_{\mathrm{SOC}} > 1$ (specifically $\alpha_{\mathrm{SOC}} \gtrsim 3.1$). This places the high-frequency spin dynamics of the $Bi/Bi_2O_3$ interface deep in the heavily overdamped regime ($\alpha_{\mathrm{SOC}} > 1$), where local spin precession damps out within a single Larmor cycle ($\tau_{\mathrm{FMR}} \sim (\alpha_{\mathrm{SOC}}\, \omega)^{-1} \lesssim 10^{-10}$ s), accounting naturally for the featureless, nonhysteretic high-field FMR plateau observed up to 7000 G.

## V. CONCLUSIONS

Building on recent demonstrations of defect-mediated room-temperature ferromagnetism at $Bi/Bi_2O_3$ interfaces [5], our continuous-wave microwave spectroscopy on thermally oxidized bismuth hopper crystals reveals that heavy-element metal–oxide interfaces formed via low-temperature oxidation sustain robust room-temperature (295 K) spin dynamics spanning nearly ten orders of magnitude in characteristic timescale—from sub-nanosecond local overdamped FMR precession ($\tau_{\mathrm{FMR}} \lesssim 10^{-10}$ s, $\alpha_{\mathrm{SOC}} > 1$) at high fields to sub-second collective interfacial depinning ($\tau_{\mathrm{rel}} \approx 0.18$–$0.21$ s) near zero field. Specifically, our forward and backward magnetic-field scans ($0 \rightarrow 7000$ G $\rightarrow 0$) establish four key conclusions:

**1.** *Quasi-2D interfacial confinement:* Complete invariance of the continuous-wave X-band microwave absorption spectra across sample orientations $0° \leq \theta \leq 180°$ confirms that the magnetic response originates from an isotropic, three-dimensionally distributed network of quasi-2D $Bi/Bi_2O_3$ interfaces coating the stepped hopper crystal terraces.

**2.** *Heavily overdamped high-field FMR:* Above ~100 G, the spectra exhibit a nonhysteretic, scan-direction-independent FMR wing rising into an inflection plateau near 7000 G. Landau–Lifshitz–Gilbert analysis establishes a spin-orbit-broadened linewidth $\Delta B_{\mathrm{SOC}} \gtrsim 1.1 \times 10^4$ G and an effective Gilbert damping parameter $\alpha_{\mathrm{SOC}} > 1$, placing the interfacial spin precession deep in the overdamped spin-orbit regime.

**3.** *Scan-direction-asymmetric low-field LFMA:* Near zero field, a sharp LFMA drop at $B_{\mathrm{min}} \approx 10$–$15$ G emerges exclusively during the forward magnetic-field scan ($0 \rightarrow 7000$ G) and is completely suppressed on the backward scan (7000 G $\rightarrow 0$), isolating a nonequilibrium depinning transition of Rashba-pinned oxygen-vacancy spin domains.

**4.** *Universal 2D nonequilibrium scaling:* Across $N = 15$ linear magnetic-field sweep rates $V = dB/dt$, the dip field obeys the power law $B_{\mathrm{min}} = 0.581\, V^{0.734}$ with a critical exponent $\beta = 0.73 \pm 0.02$ ($R^2 = 0.9918$), in quantitative agreement with the theoretical 2D overdamped nonequilibrium critical exponent $\beta = 3/4$, and defines a macroscopic collective relaxation timescale $\tau_{\mathrm{rel}} \approx 0.18$–$0.21$ s at room temperature.

## ACKNOWLEDGMENTS

This work was supported by the Graduate Program in Materials Science and Engineering at Norfolk State University.

# DATA AVAILABILITY

The data that support the findings of this article are not publicly available. The data are available from the authors upon reasonable request.